\documentclass[conference]{IEEEtran}
\usepackage[
  letterpaper,
  left=0.625in,
  right=0.625in,
  top=0.735in,
  bottom=1.05in
]{geometry}

\newif\iffull
\fulltrue

\usepackage[utf8]{inputenc} 
\usepackage[T1]{fontenc}
\usepackage{url}
\usepackage{ifthen}
\usepackage{cite}
\usepackage[cmex10]{amsmath} \usepackage{amsfonts,amssymb,dsfont}
\newtheorem{definition}{Definition}
\newtheorem{theorem}{Theorem}

\newtheorem{lemma}{Lemma}
\newtheorem{remark}{Remark}
\newtheorem{assumption}{Assumption}
\newtheorem{claim}{Claim}

\DeclareMathOperator{\supp}{supp}
\usepackage{enumerate}
\usepackage{nicefrac}
\usepackage{tikz}
\usetikzlibrary{positioning,shapes,arrows}
\usepackage{mathtools}

\DeclarePairedDelimiterX{\infdiv}[2]{(}{)}{#1\;\delimsize\|\;#2}
\newcommand{\Dkl}{D\infdiv}

\DeclarePairedDelimiter{\norm}{\lVert}{\rVert}

\usepackage[capitalize,noabbrev]{cleveref}
\crefname{claim}{Claim}{Claims}
\crefname{assumption}{Assumption}{Assumptions}

\IEEEoverridecommandlockouts

\begin{document}
\title{A converse result for empirical coordination in the finite-blocklength regime\iffull---Extended version\fi}\par

\author{\IEEEauthorblockN{Olivier Massicot$^*$, Giulia Cervia$^\dagger$ and Ma\"el Le Treust$^\ddagger$}
  \IEEEauthorblockA{$^*$Univ. Rennes, CNRS, Inria, IRISA UMR 6074, F-35000 Rennes, France, Email: olivier.massicot@cnrs.fr\\
  $^\dagger$IMT Nord Europe, Institut Mines-Telecom, Centre for Digital Systems, Lille, Email: giulia.cervia@imt-nord-europe.fr\\
  $^\ddagger$CNRS, LAMSADE, Université Paris-Dauphine PSL, Paris, France, Email: mael.le-treust@cnrs.fr
  }\thanks{This work was supported by the French National Agency for Research (ANR) via the project n°ANR-22-PEFT-0010 of the France 2030 program PEPR r\'eseaux du Futur. Ma\"el Le Treust gratefully acknowledges the support of the ANR under grant ANR SCOCOS (ANR-25-CE26-0626).}
}

\maketitle

\begin{abstract}
  Empirical coordination offers a way to understand how agents can coordinate actions under communication constraints. This paper investigates the finite-blocklength regime of this problem, where the encoder and decoder aim to produce a sequence of action pairs that is jointly typical with respect to a target distribution. Leveraging the method of types and the saddle-point property of Lagrange multipliers, we derive a converse result. The approach extends more broadly to classical rate-distortion, where it identifies tilted information with the Lagrange multiplier associated with the source constraint in the rate-distortion single-letter program, pointing toward a unified framework for converse results across coding problems. 
  The resulting bound does not match our achievability result from our previous paper\cite{massicot2026empirical}. To resolve this discrepancy, we apply the result to distribution subsets of the original typicality set of distributions. This refinement proves to be effective up to the first-order asymptotics, but fails to capture the second-order behavior accurately, leaving the question largely open.
\end{abstract}

\section{Introduction}

Empirical coordination provides a framework for studying how agents coordinate actions under communication constraints. Its origins can be traced to Wyner's common-information model \cite{1055346}, while subsequent work characterized coordination in multi-agent networks \cite{5550277,cuff2011coordination} and from a game-theoretic perspective \cite{gossner2006optimal}. The framework has also been extended to joint source-channel settings \cite{le2017joint} and to strong coordination over noisy channels \cite{cervia2020strong}.

Finite-blocklength information theory, pioneered for channel coding by Polyanskiy et al. \cite{polyanskiy2010channel} and for lossy source coding by Kostina and Verdú \cite{kostina2012fixed}, quantifies the trade-offs that arise when the blocklength is finite. This perspective has since been developed for a range of communication and information-processing problems \cite{mary2016finite,shkel2013converse,shkel2014mismatched,hentila2020polar,egan2025risk,liu2025nonasymptotic,gunlu2025low,gunlu2024nonasymptotic,nikbakht2022joint,nikbakht2022dirty}.

Taking a largely unexplored angle---apart, perhaps, from the work of Cervia et al. \cite{cervia2019fixed} on strong coordination---, this article studies empirical coordination in the finite-blocklength regime. Specifically, the encoder and decoder aim to produce a sequence of action pairs that is jointly typical with respect to a target distribution.

Our previous work \cite{massicot2026empirical} established an achievability result for this problem, but left the converse open. The goal of this article is to close that gap: we derive a converse bound, compare it with our earlier achievability result, and clarify how far each captures the true behavior of $\mathsf R(n,\epsilon)$.

\Cref{thm:converse} is our main converse result; its proof rests on the saddle-point property of Lagrange multipliers together with the Berry--Esseen theorem. We find that this approach applies more broadly than initially anticipated, extending to classical rate-distortion scenarios where it naturally identifies the tilted information as the Lagrange multiplier associated with the source constraint. This observation, developed in \Cref{rm:lagrange}, hints at a unified perspective for deriving converse results across different coding problems.

The difference between the first-order term of the converse and our earlier achievability bound \cite{massicot2026empirical} reveals an opportunity to sharpen the latter by targeting smaller, more relevant subsets of the original typicality set of distributions; the resulting refinement is given in \Cref{thm:achievability}. 
Together, the two results agree at first order (\Cref{thm:match}), but the achievability bound still fails to capture the usual second-order term. We believe this gap reflects a limitation of the achievability method itself, rather than of the problem, and calls for more refined techniques.

Both bounds rely on the Berry--Esseen theorem, but through different quantities: the variance of the Lagrange multiplier for the converse, and the variance of the ``conditional information density'' for the achievability. Tellingly, in the lossy source coding scenario the former reduces to the tilted information of Kostina and Verdú \cite{kostina2012fixed} (see \Cref{rm:lagrange}), so that our converse recovers theirs as a special case. This suggests that the saddle-point approach pursued here is the closest to the actual ground truth, and that a matching achievability argument built on the same principle is the natural next step.

\begin{figure}
\begin{center}
\begin{tikzpicture}[scale=0.8, node distance=1.5cm]\node (source) at (0,0) [circle,thick,draw,minimum size=0.8cm] {$P_U$};
\node (enc) [right=1cm of source,rectangle,thick,draw,minimum size=0.8cm] {Enc};
\node (dec) [right=of enc,rectangle,thick,draw,minimum size=0.8cm] {Dec};
\node (sink) [right=of dec] {};

\draw [thick,>=stealth,->] (source) -- node[above] {$U^n$} (enc);
\draw [thick,>=stealth,->] (enc) -- node[above] {$M\in\mathcal M$} (dec);
\draw [thick,>=stealth,->] (dec) -- node[above] {$V^n$} (sink);

\end{tikzpicture}
\end{center}
\caption{Rate-constrained empirical coordination problem: $\mathcal M$ is a fixed finite message set. The objective of the encoder and decoder is to coordinate their actions in order to make the empirical distribution $\hat P_{UV}$ of the pair $(U^n,V^n)$ close to the target distribution $P_{UV}$ as often as possible.}
\label{fig:scheme}
\end{figure}
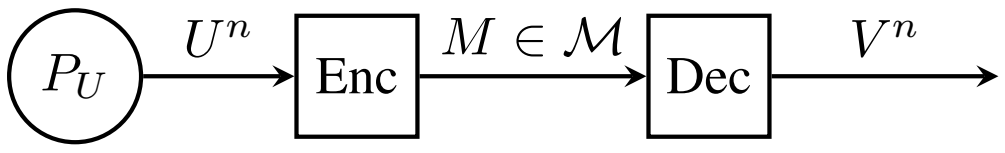

\subsection{Notation and assumptions}

Throughout this article, $\mathcal U,\mathcal V$ are finite sets, $P_{UV}\in\Delta(\mathcal U\times\mathcal V)$ is a fixed joint probability distribution where $\Delta(\mathcal X)$ denotes the set of all probability distributions over a finite set $\mathcal X$.

In order to simplify the exposition, we make the following generic assumption throughout the article.
\begin{assumption}[Genericity]\label{ass:generic}
  The distribution $P_{UV}$ has full support and the conditional probabilities $(P_{U|V}(u|v))_{v\in\mathcal V}$ are all distinct, for each fixed $u\in\mathcal U$.
\end{assumption}

When clear from context, we will omit the subscript variables and write $P(u)$ instead of $P_U(u)$ for $u\in\mathcal U$, likewise for $P_V$, the conditional probability $P_{V|U}$, the joint probability $P_{UV}$, and any other distribution. For a symbol $u\in\mathcal U$, we also let $P_{V|u}$ denote the distribution over $\mathcal V$ defined by $P_{V|u}(v) = P_{V|U}(v|u)$.

We let $U,U_t$ be i.i.d. random variables with distribution $P_U$ with $t = 1,2,\dots$. We let $\mathsf{Var}$ denote the variance of random variables and let $\Dkl{\cdot}{\cdot}$ denote the Kullback--Leibler divergence, measured in bits. More generally, base 2 is used throughout this article (with $\log$ in base 2, and $\ln$ in base $e$).

Below, we define the notion of typicality with respect to the fixed joint distribution $P_{UV}$, and a fixed sequence of thresholds $(\delta_n)$ satisfying the $\delta$-convention, \cite[Convention 2.11]{csiszar2011information}.

\begin{assumption}[$\delta$-convention]
  \label{ass:deltaconv}
  $(\delta_n)_{n\in\mathbb N}$ is a sequence of positive real numbers such that $\delta_n \to_n 0$ yet $n\delta_n^2\to_n\infty$.
\end{assumption}

With this convention in hand, we say that a sequence $(u^n,v^n)$ is \emph{jointly typical,} denoted $(u^n,v^n) \in \mathcal T^n(UV)$ (without explicit dependence on $P_{UV}$ nor $(\delta_n)$), if 
for all $(u,v)\in\mathcal U\times\mathcal V$,
  \begin{equation}
    \left|\frac1nN(u,v|u^n,v^n) - P(u,v)\right| \leq \delta_n,
  \end{equation}
  where $N(u,v|u^n,v^n)$ is the number of occurrences of the pair $(u,v)$ in the sequence $(u^n,v^n)$. 

Equivalently, define the empirical distribution $\hat P_{UV}$ of the pair $(U^n,V^n)$ as
\begin{equation}
    \hat P(u,v) = \frac1n N(u,v|U^n,V^n).
\end{equation}
Then $(U^n,V^n)$ is typical if and only if $\|\hat P_{UV}-P_{UV}\|_\infty \leq \delta_n$, i.e., if and only if $\hat P_{UV} \in \mathcal N_{\delta_n}(P_{UV})$, where for all $\delta\geq0$,
\begin{equation}
	\mathcal N_\delta(P_{UV}) \triangleq \{Q_{UV}\in\Delta(\mathcal U\times\mathcal V), 
  ~\|Q_{UV}-P_{UV}\|_\infty\leq \delta\}.
\end{equation}

\subsection{Formulation of the problem}

An encoder observes the sequence $U^n=(U_1,\dots,U_n)$ and sends a message $M$ to a decoder, which produces an output sequence $V^n$, as depicted in \cref{fig:scheme}. The goal of the encoder and decoder is to coordinate the decoder output with the source sequence, more specifically to make the sequences $(U^n,V^n)$ jointly typical with respect to $P_{UV}$ \emph{as often as possible.} The only constraint is that $n$ is fixed, and the message $M$ must be in a fixed finite set $\mathcal M$.

\begin{definition}
  \label{def:achiev}
  The distribution $P_{UV}$ is $(n,|\mathcal M|,\epsilon)$-achievable with $\epsilon>0$ if there exists a code $(\sigma,\tau)$ producing message $M=\sigma(U^n)$ and output $V^n=\tau(M)$ such that
  \begin{equation}
    \mathbb P[(U^n,V^n) \not\in \mathcal T^n(UV)] \leq \epsilon.
  \end{equation}
  Such a code is called an $(n,|\mathcal M|,\epsilon)$-code. 
  Accordingly, we define the optimal rate as
  \begin{equation}
    \!\mathsf R(n,\epsilon)\!
    \triangleq\! \min\!\left\{\frac{\!\log |\mathcal M|}n, P_{UV}\text{ is $(n,|\mathcal M|,\epsilon)$-achievable}\!\right\}\!.
  \end{equation}
  The dependence on $P_{UV}$ and $(\delta_n)_n$ is left implicit henceforth.\end{definition}

This article is concerned with characterizing the convergence of $\mathsf R(n,\epsilon)$ as $n\to\infty$. The next section presents our main results. \iffull The detailed detailed proofs of \Cref{thm:achievability,thm:match} are in appendix, along with the remaining details of the proof of \Cref{thm:converse}.\else An extended version of this work is available online \cite{extended}. It contains detailed proofs of \Cref{thm:achievability,thm:match}, and the remaining details of the proof of \Cref{thm:converse}.\fi

\section{Main results}

\subsection{The converse result}

The main result of this article is the following converse bound on the optimal rate $\mathsf R(n,\epsilon)$, its formal proof is deferred to \Cref{sec:proofs}. It leverages the Lagrange multipliers of the source constraint of \eqref{eq:istar_delta}. This program is the natural optimization program that defines the minimum rate expected to be necessary to achieve the desired level of performance with a \emph{fixed} typicality threshold.

 \begin{theorem}
  \label{thm:converse}
  Under \Cref{ass:generic,ass:deltaconv}, for all $\epsilon\in(0,1)$ fixed, as $n$ tends to infinity, 
    \begin{equation}
      \mathsf R(n,\epsilon) \geq I^*(\delta_n) + \sqrt{\frac{V^*(\delta_n)}n} \mathcal Q^{-1}(\epsilon) + O\!\left( \frac{\log n}{n}\right),
    \end{equation}
    where $\mathcal Q$ is the Gaussian tail function, 
    where for all $\delta \geq 0$,
    \begin{subequations}
    \label{eq:istar_delta}
    \begin{align}
      I^*(\delta) &\triangleq \min_{Q_{UV}} && \Dkl{Q_{UV}}{P_UQ_V} \\&\mathrel{\phantom{\triangleq\;}}\text{s.t.} && \forall u \in \mathcal U,~Q(u) = P(u), \label{eq:sourcecons} \\
      &&& \forall (u,v) \in \mathcal U\times\mathcal V, \label{eq:typcons}\\
      &&& \quad P(u,v) - \delta \leq Q(u,v) \leq P(u,v) + \delta. \nonumber
    \end{align}
    \end{subequations}
    where $\Lambda(\delta) \subset \mathbb R^{\mathcal U}$ denotes the set of Lagrange multipliers $\lambda \in \mathbb R^{\mathcal U}$ associated with the source constraint \eqref{eq:sourcecons} at the unique (for $\delta$ small enough) optimal solution $Q^*_{UV}(\delta)$, and where $V^*(\delta)$ denotes the largest variance of vectors in $\Lambda(\delta)$, i.e.,
    \begin{equation}
      V^*(\delta) \triangleq \max_{\lambda \in \Lambda(\delta)} ~\mathsf{Var}[\lambda(U)],
    \end{equation}
    with $\lambda \in \mathbb R^{\mathcal U}$ viewed as a function $\lambda \colon \mathcal U\to\mathbb R$ of the random variable $U$.
\end{theorem}

The key inequality that makes this converse possible is the saddle-point property of the Lagrange multipliers. Indeed, the Lagrangian of \eqref{eq:istar_delta} is given by
\begin{align}
  \mathcal L(Q_{UV}, \lambda, \alpha, \beta) &= \Dkl{Q_{UV}}{P_UQ_V} \label{eq:fulllagrangian} \\ 
  &\quad+ \sum_{u \in \mathcal U} \lambda_u (P(u) - Q(u)) \nonumber \\ 
  &\quad+ \sum_{(u,v) \in \mathcal U\times\mathcal V} \alpha_{uv} (P(u,v) - \delta - Q(u,v)) \nonumber\\
  &\quad+ \sum_{(u,v) \in \mathcal U\times\mathcal V} \beta_{uv} (Q(u,v) - P(u,v) - \delta), \nonumber
\end{align}
for $Q_{UV} \in \mathbb R^{\mathcal U\times\mathcal V}_{>0}$ \emph{a strictly positive vector} indexed by $\mathcal U\times\mathcal V$, $\alpha,\beta\in\mathbb R^{\mathcal U\times\mathcal V}_{\geq 0}$ KKT multiplier vectors associated with the typicality constraints \eqref{eq:typcons} and $\lambda\in\mathbb R^{\mathcal U}$ a Lagrange multiplier vector associated with the source constraint \eqref{eq:sourcecons} ($\lambda_u\in\mathbb R$ denotes the $u$-th component of $\lambda \in \mathbb R^{\mathcal U}$). 
Note that the objective is explicitly convex and is defined over all positive vectors $Q_{UV} \in \mathbb R^{\mathcal U\times\mathcal V}_{>0}$ (not just probability distributions) through the usual formula,
\begin{equation}
  \Dkl{Q_{UV}}{P_UQ_V} = \sum_{(u,v) \in \mathcal U\times\mathcal V} Q(u,v) \log \frac{Q(u,v)}{P(u)Q(v)}.
  \end{equation}

\begin{claim}
  \label{clm:saddle_point}
  For all $\delta>0$, Program \eqref{eq:istar_delta} is convex and 
  $Q^*_{UV}$ is an optimal solution if and only if there are KKT multipliers $(\lambda^*,\alpha^*,\beta^*)$ such that $(Q^*_{UV}, \lambda^*,\alpha^*,\beta^*)$ is a saddle point of $\mathcal L$, i.e., such that for all $Q_{UV}$, and vectors $\lambda$ and $\alpha,\beta\geq0$,
  \begin{equation} 
    \mathcal L(Q^*_{UV}, \lambda,\alpha,\beta) 
    \!\leq\! \mathcal L(Q^*_{UV}, \lambda^*,\alpha^*,\beta^*)
    \!\leq\! \mathcal L(Q_{UV}, \lambda^*,\alpha^*,\beta^*). \label{eq:saddle}
  \end{equation}
\end{claim}

\begin{IEEEproof}
  The objective is convex, defined on all strictly positive vectors and all the constraints are affine. Moreover, Slater's condition holds: there exists a point ($P_{UV}$, for instance) which strictly satisfies the inequality constraints and satisfies the equalities exactly. Therefore, 
  strong duality holds, hence the claimed saddle-point condition. See for instance \cite[Chapter 5.4]{vandenberghe2004convex} for an exposition.
\end{IEEEproof}

Note that, since the objective and constraints are smooth, the saddle-point conditions are equivalent to the KKT conditions. For the converse, however, we only need the right inequality of \eqref{eq:saddle}. Restricting it to $Q_{UV}\in\mathcal N_\delta(P_{UV})$ gives the following key lemma; uniqueness of the optimal solution is established later by \Cref{lem:vnprop}.

\begin{lemma}
  \label{lem:saddle_inequality}
  For all $Q_{UV} \in \mathcal N_\delta(P_{UV})$ and $\lambda \in \Lambda(\delta)$, 
  \begin{equation}
    I^*(\delta) \leq \Dkl{Q_{UV}}{P_UQ_V} + \langle \lambda, P_U - Q_U \rangle,
  \end{equation}
  where $\langle \cdot, \cdot \rangle$ denotes the standard inner product. 
\end{lemma}
\begin{IEEEproof}
  By \Cref{clm:saddle_point}, there exist $\alpha^*,\beta^* \in \mathbb R^{\mathcal U\times\mathcal V}_{\geq 0}$ such that $(Q^*_{UV}(\delta), \lambda, \alpha^*, \beta^*)$ is a saddle point, and in particular such that the right inequality of \eqref{eq:saddle} holds. 
  Using the optimality of $Q^*_{UV}(\delta)$,
  \begin{align}
    I^*(\delta) &= I(Q^*_{UV}(\delta)) = \mathcal L(Q^*_{UV}(\delta), \lambda,\alpha^*,\beta^*) \nonumber\\
    &\le \mathcal L(Q_{UV}, \lambda,\alpha^*,\beta^*) \\
    &\leq \Dkl{Q_{UV}}{P_UQ_V} + \langle \lambda, P_U - Q_U \rangle, \label{eq:ineqlag}
  \end{align}
  where \eqref{eq:ineqlag} stems from the definition of the Lagrangian \eqref{eq:fulllagrangian}, the non-negativity of the KKT multipliers (i.e., $\alpha^*,\beta^*\geq0$) and the fact that $Q_{UV} \in \mathcal N_\delta(P_{UV})$.
\end{IEEEproof}

This inequality is instrumental in deriving the converse result, specifically because it allows us to link the method of types (which speaks in terms of $\Dkl{\hat P_{UV}}{P_U \hat P_V}$ as we will see)
with a sum of i.i.d. random variables $\lambda(U_t)$ for $t=1,\dots,n$ whose behavior is accurately quantified by the Berry--Essen theorem.

\begin{remark}
  \label{rm:lagrange}
  In the rate-distortion scenario, Program \eqref{eq:istar_delta} is replaced by
  \begin{subequations}
  \begin{align}
    \min_{Q_{UV}} &\quad\Dkl{Q_{UV}}{P_UQ_V} \\\text{s.t.} &\quad\forall u \in \mathcal U,~Q(u) = P(u), \label{eq:sourcecons2} \\
    &\quad\sum_{(u,v) \in \mathcal U\times\mathcal V} d(u,v) Q(u,v) \leq D, \label{eq:distcons}
  \end{align}
  \end{subequations}
  where $d \colon \mathcal U \times \mathcal V \to \mathbb R$ is the distortion measure and $D$ is the distortion threshold. Its associated Lagrangian is, for all $Q_{UV} \in \mathbb R^{\mathcal U \times \mathcal V}_{>0}$, $\lambda \in \mathbb R^{\mathcal U}$, and $\nu \geq 0$:
  \begin{equation}
    \begin{aligned}
      \mathcal L(Q_{UV}, \lambda, \nu) &= \Dkl{Q_{UV}}{P_UQ_V}
      + \sum_{u \in \mathcal U} \lambda_u (P(u) - Q(u)) \\
      &\quad + \nu \left(\sum_{(u,v) \in \mathcal U\times\mathcal V} d(u,v) Q(u,v) - D\right).
    \end{aligned}
  \end{equation}
  For this problem, provided standard regularity conditions hold, the optimal solution $P^*_{UV}$ is unique. Moreover, the KKT conditions are both necessary and sufficient for optimality, and the Lagrange multipliers $\lambda^*,\nu^*$, which correspond respectively to the source constraint \eqref{eq:sourcecons2} and the distortion constraint \eqref{eq:distcons}, are unique. The tilted information, defined explicitly (see \cite[Definition~6]{kostina2012fixed}) through the Lagrange multiplier $\nu^*$ and optimal solution $P^*_{UV}$ by
  \begin{equation}
    \jmath_U(u,d) = \ln \frac1{\sum_{v \in \mathcal V} P^*(v) e^{-\nu^* (D-d(u,v))}},
  \end{equation}
  happens to coincide with $\lambda^*$ up to an additive constant. This constant is inconsequential in the variance: $\mathsf{Var}[\jmath_U(U,d)] = \mathsf{Var}[\lambda^*(U)]$. As a result, \Cref{thm:converse} mirrors exactly the converse expansion of the classical rate-distortion problem. In fact, the tools we developed here to obtain a converse result for the problem of empirical coordination are powerful enough to attack the classical rate-distortion problem as well. Our approach provides a unified framework for converse results in more general coding problems, and offers a new perspective on the meaning of the tilted information: it is the Lagrange multiplier vector respective to the source constraint in the relevant single-letter optimization program. This insight shows that the saddle-point inequality presented here (\Cref{lem:saddle_inequality} and its ulterior rewriting, \Cref{lem:saddle_inequality2}) along with \Cref{lem:genconverse} (and its generalization \Cref{lem:genconversebis}) delineate the right path to follow to obtain a tight converse result. 
  
\end{remark}

\begin{remark}
  The quantity $I^*(\delta)$ corresponds to the optimal rate for empirical coordination under a \emph{fixed} typicality threshold $\delta$---this can be obtained from standard empirical coordination results \cite{5550277}. 
\end{remark}

\smallskip

For our particular problem, the KKT conditions yield an explicit description
of the optimizer and its associated Lagrange multipliers; this affords us the following.

\begin{lemma}
  \label{lem:vnprop}
  Under \Cref{ass:generic}, for all $\delta>0$ small enough, there exists a unique optimal solution $Q^*_{UV}(\delta)$ which depends affinely on $\delta$, and the set of Lagrange multipliers $\Lambda(\delta)$ takes the form of a product of compact intervals:
  \begin{equation}
    \Lambda(\delta) = \prod_{u \in \mathcal U} [\underline{\lambda}_u(\delta), \overline{\lambda}_u(\delta)],
  \end{equation}
  where the endpoint functions $\underline\lambda,\overline\lambda$ are continuous. In particular, $V^*(\delta)$ is continuous in $\delta$ and has a limit as $\delta$ vanishes.

\end{lemma}

\begin{remark}
  The function $I^*$ is nonnegative, nonincreasing, convex, continuous and differentiable at $0$. \iffull This is the subject of \Cref{lem:istarprop}.\fi In particular,
  \begin{equation}
    I^*(\delta_n) = I^*(0) + \partial_+ I^*(0) \delta_n + o(\delta_n),
  \end{equation}
  where $\partial_+I^*(0)\leq0$ denotes the right derivative of $I^*$ at $0$.
\end{remark}

\Cref{thm:converse} thus assumes the expected form of a finite-blocklength regime bound and challenges our previous achievability results in that the converse bound amounts to $I^*(0) + \partial_+I^*(0) \delta_n + o(\delta_n)$, whereas our previous achievability result only guarantees an achievability bound of the order $I^*(0) + o(\delta_n)$. This first-order discrepancy motivates the refined achievability theorem presented next.

\subsection{A refined achievability result}

As a counterpoint to \Cref{thm:converse}, we present the following achievability result, refining our earlier result \cite[Theorem 1]{massicot2026empirical}.

\begin{theorem}
  \label{thm:achievability}
  Under \Cref{ass:generic,ass:deltaconv}, for all $\epsilon\in(0,1)$ fixed, as $n$ tends to infinity, 
	\begin{equation}
    \label{eq:achiv_expansion}
		\mathsf R(n,\epsilon) \leq I(P^n_{UV}) + \sqrt{\frac{V(P^n_{UV})}{n}} \mathcal Q^{-1}(\epsilon) + o\!\left(\frac1{\sqrt n}\right), \end{equation}
  where
  \begin{equation}
    P^n_{UV} = (1-\eta_n) Q^*_{UV}(\delta_n) + \eta_n P_{UV},
  \end{equation}
  where $(\eta_n)_n$ is any vanishing sequence such that $n\eta_n^2\delta_n^2 \to_n \infty$, where $Q^*_{UV}(\delta)$ is the unique optimal solution of \eqref{eq:istar_delta}, where $I(Q_{UV}) = \Dkl{Q_{UV}}{Q_U Q_V}$ denotes the mutual information of $(U,V) \sim Q_{UV}$, and where $V(Q_{UV})$ is the ``free dispersion'' associated with a distribution $Q_{UV}$:
  \begin{equation}
    V(Q_{UV}) 
    \triangleq \sum_{u \in \mathcal U} Q(u) \left(\Dkl{Q_{V|u}}{Q_V} - I(Q_{UV})\right)^2.
  \end{equation} 
\end{theorem}

The term ``free dispersion,'' coined here, emphasizes that
it naturally emerged from an unconstrained type approximation \cite[Lemma 2]{massicot2026empirical}. The formula amounts to the variance of the ``conditional information density'' $\Dkl{Q_{V|U}}{Q_V}$ (when $U \sim Q_U$), whose expectation is $I(Q_{UV})$.

\begin{remark}
  For a distribution $A_X\in\Delta(\mathcal X)$ over $\mathcal X$ finite, we let $\pi_{A_X}$ denote the minimum non-zero probability of $A_X$, i.e., $\pi_{A_X} = \min_{x\in\supp A_X} A(x)>0$. With this notation, if $n\delta_n^2 \eta_n^2 \pi_{P_U}^2 \geq \ln n$, the asymptotic term $o(\nicefrac1{\sqrt n})$ in \eqref{eq:achiv_expansion} can be replaced with $O(\nicefrac{\log n}n)$.
\end{remark}

\Cref{thm:achievability} is obtained by first specializing \cite[Theorem~2]{massicot2026empirical} to different targets and then carefully choosing the target distribution $P_{UV}^n$ to align as much as possible with the optimal solution $Q^*_{UV}(\delta_n)$ without violating the interiority requirement of the unconstrained type approximation.

\subsection{Relating the achievability and converse bounds}

The converse and achievability bounds agree at first order, hence the first-order term in the expansion of $\mathsf R(n,\epsilon)$ is accurately captured. \par
\begin{theorem}
  \label{thm:match}
  Under \Cref{ass:generic,ass:deltaconv}, for all $\epsilon\in(0,1)$ fixed, as $n$ tends to infinity, 
  \begin{equation}
    \mathsf R(n,\epsilon) = I^*(\delta_n) + o(\delta_n).
  \end{equation}
\end{theorem}

This theorem identifies the first-order behavior accurately but unfortunately obscures any potential insight into the second-order term, which remains elusive in our current analysis. In fact, the free dispersion term $V(P^n_{UV})$ of \Cref{thm:achievability} is a priori unrelated to the maximum variance $V^*(\delta_n)$ of \Cref{thm:converse}. In light of \Cref{rm:lagrange}, the achievability argument appears incomplete, and $V^*(\delta_n)$ may be a better clue to the true second-order behavior of $\mathsf R(n,\epsilon)$.

\section{Proof of the converse result}
\label{sec:proofs}

\subsection{A general converse lemma}

\begin{lemma}
  \label{lem:genconverse}
  For all functions $\jmath \colon \mathcal U \to \mathbb R$, $\gamma\in\mathbb R$ and $(n,|\mathcal M|,\epsilon)$-codes, we have the following bound:
  \begin{align}
    \label{eq:genpreBE}
    &\mathbb P\!\left[\sum_{t=1}^n \jmath(U_t) \geq \log |\mathcal M| + \gamma\right] \\
    &\quad\leq \epsilon + 2^{-\gamma} (n+1)^{|\mathcal U||\mathcal V|} \sup_{Q_{UV}\in\mathcal N}2^{n(\langle \jmath, Q_U\rangle-\Dkl{Q_{UV\!\!}}{\!\!P_UQ_V})}, \nonumber
  \end{align}
  where $\mathcal N = \mathcal N_{\delta_n}(P_{UV})$ for the sake of brevity.
\end{lemma}

\begin{IEEEproof}[Proof of \Cref{lem:genconverse}]
  To leverage the method of types, we will write:
  \begin{equation}
    \jmath(u^n)
    \triangleq 
    \sum_{t=1}^n \jmath(u_t)
    = n\langle \jmath, \hat P_U\rangle,
  \end{equation}
  where $\hat P_U$ denotes the type of $u^n$. More generally, we let $\hat P_{UV}$ denote the type of $(U^n,V^n)$ or $(u^n,v^n)$ depending on the context below.

  Let $(\sigma,\tau)$ be an $(n,|\mathcal M|,\epsilon)$-code and denote by $U^n,M,V^n$ the corresponding random variables induced by the code. For all $\gamma\in\mathbb R$,
\begin{align}
	&\mathbb P[\jmath(U^n) \geq \log |\mathcal M| + \gamma] -\epsilon\\
	&\leq \mathbb P[\jmath(U^n) \geq \log |\mathcal M| + \gamma, ~\hat P_{UV}\in \mathcal N] \\
	&\leq \sum_{u^n,m,v^n} P(u^n) P(m|u^n) P(v^n|m) \mathds1_{\hat P_{UV}\in \mathcal N} \mathds1_{\jmath(u^n) \geq \log |\mathcal M| + \gamma} \\
	&\leq \sum_{u^n,m,v^n} P(u^n) P(v^n|m) \mathds1_{\hat P_{UV}\in \mathcal N} \frac{2^{\jmath(u^n)-\gamma}}{|\mathcal M|} \\
	&\leq 2^{-\gamma} \sum_{u^n,v^n} P(u^n) Q(v^n) \mathds1_{\hat P_{UV}\in \mathcal N} 2^{\jmath(u^n)} \\
	&\leq 2^{-\gamma} \sup_{v^n\in\mathcal V^n} \sum_{u^n} P(u^n) \mathds1_{\hat P_{UV}\in \mathcal N} 2^{\jmath(u^n)},
\end{align}
where $P(u^n,m,v^n)$ is the probability of the triple $(u^n,m,v^n)$ under the source distribution $P_U$ and the fixed code, and $Q_{MV^n}$ is the probability distribution defined as $Q(m,v^n) = \frac1{|\mathcal M|} P(v^n|m)$.

We may now leverage the method of types: for any given sequence $v^n\in\mathcal V^n$,
\begin{align}
  &\sum_{u^n} P(u^n) \mathds1_{\hat P_{UV}\in \mathcal N} 2^{\jmath(u^n)} \\
  &= \sum_{T_{U|V}} \sum_{\substack{u^n: \\ \hat P_{U|V} = T_{U|V}}} P(u^n) \mathds1_{\hat P_{UV}\in \mathcal N} 2^{n \langle \jmath, \hat P_U\rangle} \\
  &= \sum_{T_{U|V}} \mathbb P[\hat P_{U|V} = T_{U|V}] \mathds1_{\hat P_{UV}\in \mathcal N} 2^{n \langle \jmath, \hat P_U\rangle} \\
  &\leq \sum_{T_{U|V}} 2^{-n\Dkl{T_{U|V\!\!}}{\!\!P_U|\hat P_V}} \mathds1_{T_{U|V}\hat P_V\in \mathcal N} 2^{n \langle \jmath, T_U\rangle } \label{eq:methodoftypes}\\
  &\leq (n+1)^{|\mathcal U||\mathcal V|} \sup_{Q_{UV}\in\mathcal N}~2^{n(\langle \jmath, Q_U\rangle-\Dkl{Q_{UV\!\!}}{\!\!P_U Q_V})}, \label{eq:worst}\end{align}
where \eqref{eq:methodoftypes} follows from \cite[Lemma~2.6]{csiszar2011information}, and \eqref{eq:worst} follows from upper bounding each summand by the supremum over all distributions and the fact that there are at most $(n+1)^{|\mathcal U||\mathcal V|}$ conditional types.
\end{IEEEproof}

With the very same argument, we can actually extend the converse to more general settings. Note that, below, we use the usual notion of $(n,|\mathcal M|)$-codes (i.e., pairs of function $\sigma\colon\mathcal U^n \to \mathcal M$ and $\tau\colon\mathcal M \to \mathcal V^n$), without any required error probability constraint. 

\begin{lemma}
  \label{lem:genconversebis}
  For all functions $\jmath \colon \mathcal U \to \mathbb R$, $\gamma\in\mathbb R$, $\mathcal A \subset \Delta(\mathcal U \times \mathcal V)$ and $(n,|\mathcal M|)$-codes, we have the following bound:
  \begin{align}
    &\mathbb P\!\left[\sum_{t=1}^n \jmath(U_t) \geq \log |\mathcal M| + \gamma\right] \leq \mathbb P[\hat P_{UV} \not\in\mathcal A] + \\
    &\qquad 2^{-\gamma} (n+1)^{|\mathcal U||\mathcal V|} \sup_{Q_{UV}\in\mathcal A}2^{n(\langle \jmath, Q_U\rangle-\Dkl{Q_{UV\!\!}}{\!\!P_UQ_V})}, \nonumber
  \end{align}
  where $\hat P_{UV}$ denotes the empirical distribution of $(U^n,V^n)$ induced by the code.
\end{lemma}

\subsection{Identification of the appropriate functions $\jmath$}

The missing piece of this general converse lemma (\Cref{lem:genconverse}) is the identification of the appropriate function $\jmath \colon \mathcal U \to \mathbb R$. The following lemma, a rewriting of \Cref{lem:saddle_inequality}, gives explicitly the relevant functions (those which make the exponent nonpositive, and zero at $Q^*(\delta_n)$). \par
\begin{lemma}
  \label{lem:saddle_inequality2}
  For all $Q_{UV} \in \mathcal N_\delta(P_{UV})$ and $\lambda \in \Lambda(\delta)$, 
  \begin{equation}
    \Dkl{Q_{UV}}{P_UQ_V} \geq \langle \jmath, Q_U \rangle,
  \end{equation}
  where
  \begin{equation}
    \jmath = \lambda - \langle \lambda, P_U \rangle + I^*(\delta).
  \end{equation}
\end{lemma}
\smallskip

Note that $\jmath \in \mathbb R^{\mathcal U}$ corresponds to $\lambda \in \mathbb R^{\mathcal U}$ shifted by a constant so to have mean $\langle \jmath, P_U \rangle = I^*(\delta)$. Its proof follows directly from \Cref{lem:saddle_inequality} by substituting $\lambda = \jmath - I^*(\delta) + \langle \jmath, P_U \rangle$.

\subsection{Deploying the Berry--Esseen theorem}

Combining \Cref{lem:genconverse,lem:saddle_inequality2}, we have the inequality
\begin{equation}
  \label{eq:preBE}
  \mathbb P\!\left[\sum_{t=1}^n \jmath(U_t) \geq \log |\mathcal M| + \gamma\right] \leq 2^{-\gamma} (n+1)^{|\mathcal U||\mathcal V|} + \epsilon,
\end{equation}
for all $\gamma \in \mathbb R$, whenever there exists an $(n,|\mathcal M|,\epsilon)$-code. This step is similar to \cite[Theorem~7]{kostina2012fixed}. We can 
deploy the Berry--Esseen theorem to quantify the left-hand side of \eqref{eq:preBE} and deduce a lower bound on the rate $\mathsf R(n,\epsilon)$.

\begin{IEEEproof}[Proof of \Cref{thm:converse}]
  Throughout, take $\lambda \in \Lambda(\delta_n)$ with maximal variance (which exists by \Cref{lem:vnprop}) and let $\jmath = \lambda - \langle \lambda, P_U \rangle + I^*(\delta_n)$. Note that $\mathsf{Var}[\jmath(U)] = \mathsf{Var}[\lambda(U)] = V^*(\delta_n)$.
  
  When $V^*(\delta_n)=0$, $\jmath(U^n) = n I^*(\delta_n)$ is constant (where again $\jmath(U^n) = \sum_{t=1}^n \jmath(U_t)$) . We may take $\gamma = n(I^*(\delta_n)-R)$, yielding
  \begin{align}
    I^*(\delta_n) + \frac1n \log (1-\epsilon) - |\mathcal U||\mathcal V| \frac{\log (n+1)}n \leq \mathsf R(n,\epsilon). 
  \end{align}

When $V^*(\delta_n)>0$, we can lower-bound the probability $\mathbb P[\jmath(U^n) \geq \log |\mathcal M| + \gamma]$ using the following convenient version of the Berry--Esseen theorem.

\begin{lemma}[A version of Berry--Esseen's theorem]
  \label{lem:BE}
    Let $X_1,\dots,X_n$ be i.i.d. random variables distributed according to a finitely-supported probability measure, with smallest probability mass $p>0$, mean $\mu$, and variance $\sigma^2>0$. For all $x\in\mathbb R$,
    \begin{equation}
      \left|\mathbb P\left[\frac{\sum_{i=1}^n X_i - n\mu}{\sigma\sqrt{n}} \geq x\right] - \mathcal Q(x)\right| \leq \frac{1}{2\sqrt{np}},
    \end{equation}
    where $\mathcal Q$ is the Gaussian tail function.
  \end{lemma}

Leveraging \Cref{lem:BE}, we have, for all $\gamma$,
\begin{align}
	\mathbb P[\jmath(U^n) \geq \log |\mathcal M| + \gamma]
	&\geq \mathcal Q\!\left(\frac{nR +\gamma - nI^*(\delta_n)}{\sqrt{nV^*(\delta_n)}}\right)\\
	&\quad-\frac1{2\sqrt{n \pi_{P_U}}}\nonumber.
\end{align}
With
\begin{equation}
	\gamma 
	=  |\mathcal U||\mathcal V| \log (n+1) + \log (2\sqrt{n\pi_{P_U}}),\end{equation}
we obtain from \eqref{eq:preBE},
\begin{equation}
	\mathcal Q\!\left(\frac{nR + \gamma - nI^*(\delta_n)}{\sqrt{nV^*(\delta_n)}}\right) 
	\leq\epsilon+\frac{1}{\sqrt{ n\pi_{P_U}}}.
\end{equation}
For all $n$ large enough, the right-hand side lies in $(0,1)$ (and we notice that $2\sqrt{n\pi_{P_U}} \leq n+1$), thus, 
\begin{align}
	\mathsf R(n,\epsilon)  &\geq I^*(\delta_n) + \mathcal Q^{-1}\!\left(\epsilon+\frac{1}{\sqrt{ n\pi_{P_U}}}\right) \sqrt{\frac{V^*(\delta_n)}{n}} \nonumber\\
	&\quad- (|\mathcal U||\mathcal V|+1) \frac{\log (n+1)}{n}.
\end{align}
\Cref{lem:vnprop} further establishes that $V^*(\delta_n)$ is bounded, hence the claimed inequality.
\end{IEEEproof}

\iffull
\IEEEtriggeratref{13}
\else
\IEEEtriggeratref{13}
\fi
\bibliographystyle{IEEEtran}
\bibliography{bibliofile}

\cleardoublepage

\iffull
\appendix

\subsection{Refining the achievability argument}

We first restate \cite[Theorem~2]{massicot2026empirical} for our purposes. To state this specialization, we use the notion of $(n,|\mathcal M|,\epsilon;Q_{UV},\delta)$-codes and achievability when the typicality target is some joint distribution $Q_{UV}$ (instead of $P_{UV}$) and threshold is fixed to be $\delta>0$ (instead of $\delta_n$ variable, following the \Cref{ass:deltaconv}, i.e., the $\delta$-convention, as in \cref{def:achiev}). Accordingly, we will use the notation $\mathsf R(n,\epsilon;Q_{UV},\delta)$ to denote the optimal rate in this case. The semicolon separates the variables of interest from the typicality parameters. Note that $\mathsf R(n,\epsilon;P_{UV},\delta_n) = \mathsf R(n,\epsilon)$.

\begin{theorem}[adapted from {\cite[Theorem~2]{massicot2026empirical}}]
  \label{thm:particularized}
  Let $Q_{UV}$ be a joint probability distribution and $\epsilon,\delta\in(0,1)$. For all $n$ large enough that $n\delta^2\epsilon^2\pi_{Q_{UV}}^4\geq 144$,
  \begin{align}
    &\mathsf R(n,\epsilon;Q_{UV},\delta) \nonumber\\
    &\leq I(Q_{UV}) + 5|\mathcal U||\mathcal V| \frac1n \log n
    \label{eq:mainexactineq}\\
    &+ \sqrt{\frac{V(Q_{UV})}{n}}\mathcal Q^{-1}\!\!\left(\epsilon - 3|\mathcal U|\exp(-\nicefrac{n\delta^2\pi_{Q_{UV}}^2}2)-\frac1{\sqrt{n\pi_{Q_{UV}}}}\right)\!.\nonumber
  \end{align}
  \end{theorem}

\begin{IEEEproof}[Proof of \Cref{thm:particularized}]
  The condition on $n$ obviously implies the three first conditions on $n$ in the statement of \cite[Theorem~2]{massicot2026empirical}. Moreover, it also implies that each of the two terms in the sum in the right-hand side of \cite[Eq.~(12)]{massicot2026empirical} is less than $\nicefrac\epsilon4$, hence the sum is less than $\nicefrac\epsilon2$. The conclusion thus applies, and the claimed result follows by 1) noting that the $\nicefrac2n$ terms can be absorbed into the $\nicefrac{\log(n+1)}n$ term, and that, as $n\geq144$, the same terms can be collected into $\nicefrac{\log n}n$ terms instead, and 2) gross upper bounding the terms in $\mathcal Q^{-1}$.
\end{IEEEproof}

\begin{IEEEproof}[Proof of \Cref{thm:achievability}]
Let us use \Cref{thm:particularized} to derive an upper bound on $\mathsf R(n,\epsilon) = \mathsf R(n,\epsilon;P_{UV},\delta_n)$. \Cref{thm:particularized} is derived by a random coding argument using $Q_V$ to generate codewords. As such, if used with target $\mathcal N_{\delta_n}(P_{UV})$, it aims at the center of the target. The core idea here is to leverage it by aiming at smaller subtargets instead, in order to tap into a lower mutual information that is actually available within the original target $\mathcal N_{\delta_n}(P_{UV})$. 

Ideally, we would like to target the distribution $Q^*_{UV}(\delta_n)$. However, this distribution typically lies at the edge of $\mathcal N_{\delta_n}(P_{UV})$ making it impossible to target using \Cref{thm:particularized}---one cannot find a neighborhood around $Q^*_{UV}(\delta_n)$ that sits within the target $\mathcal N_{\delta_n}(P_{UV})$. Instead, we take a vanishing sequence $(\eta_n)$ of terms in $(0,1)$ such that $n\delta_n^2\eta_n^2 \to \infty$ (e.g., $\eta_n = \min(\nicefrac12,(n\delta_n^2)^{-\nicefrac14})$) and aim for the distribution
\begin{equation}
	P^n_{UV} \triangleq (1-\eta_n) Q^*_{UV}(\delta_n) + \eta_n P_{UV}.
\end{equation}
By the triangle inequality,
\begin{equation}
	\mathcal N_{\delta_n\eta_n}(P^n_{UV}) \subset \mathcal N_{\delta_n}(P_{UV}),
\end{equation}
therefore
\begin{equation}
	\mathsf R(n,\epsilon) \leq \mathsf R(n,\epsilon;P^n_{UV},\delta_n\eta_n).
\end{equation}

We are now in a position to leverage \Cref{thm:particularized} with $Q_{UV}=P^n_{UV}$ and $\delta = \delta_n\eta_n$. For all $n$ large enough, $\delta_n \leq \nicefrac{\pi_{P_{UV}}}2$ hence $\pi_{Q_{UV}} \geq \nicefrac{\pi_{P_{UV}}}2$ for all $Q_{UV}\in\mathcal N_{\delta_n}(P_{UV})$. Therefore, for all $n$ large enough, $n(\delta_n\eta_n)^2\epsilon^2\pi_{P^n_{UV}}^4\geq 144$, and thus
\begin{align}
  &\mathsf R(n,\epsilon)\\
  &\leq I(P^n_{UV}) + 5|\mathcal U||\mathcal V| \frac{\log n}n \\
  &+ \sqrt{\frac{V(P^n_{UV})}{n}}\mathcal Q^{-1}\!\!\left(\epsilon - 3|\mathcal U|\exp(-\nicefrac{n\delta_n^2 \eta_n^2\pi_{P_U}^2}2)-\frac1{\sqrt{n\pi_{P_U}}}\right)\!. \nonumber
\end{align}
Now $P^n_{UV}$ converges to $P_{UV}$ and has the same support as $P_{UV}$, hence $V(P^n_{UV})$ converges to $V(P_{UV})$ (and in fact $V(P^n_{UV}) = V(P_{UV}) + O(\norm{P^n_{UV}-P_{UV}}_\infty)$ by smoothness of $V$), and the terms subtracted from $\epsilon$ all vanish (at rate $O(\nicefrac1{\sqrt n})$ if $n \delta_n^2 \eta_n^2 \pi_{P_U}^2 \geq \ln n$).
\end{IEEEproof}

The choice of $P^n_{UV}$ is dictated by the interiority requirement in the unconstrained type approximation. Although the optimizer $Q^*_{UV}(\delta_n)$ is the natural target suggested by the converse, it may lie on the boundary of $\mathcal N_{\delta_n}(P_{UV})$ and therefore cannot be used directly. The key fact that enables us to apply \cite[Theorem~2]{massicot2026empirical} with the subtarget distribution $P^n_{UV}$ and threshold $\delta_n \eta_n$ is that
\begin{equation}
  \mathcal N_{\delta_n \eta_n}(P^n_{UV}) \subset \mathcal N_{\delta_n}(P_{UV}),
\end{equation}
as it ensures that $\mathsf R(n,\epsilon) \leq \mathsf R(n,\epsilon;P^n_{UV},\eta_n\delta_n)$.

\subsection{A convenient version of the Berry--Esseen theorem}

\begin{IEEEproof}[Proof of \Cref{lem:BE}]
  By Shevtsova's version of the Berry--Essen theorem \cite{shevtsova2011absolute}, it is enough to prove that
  \begin{equation}
    \frac{\rho}{\sigma^3} \leq \frac{1}{\sqrt{p}},
  \end{equation}
  where $\rho = \mathbb E[|X_1-\mu|^3]$.
   
  Let $x^*$ be a point in the support of $X_1$ maximizing $|x-\mu|$. Then, 
  \begin{align}
    \rho &= \mathbb E[|X_1-\mu|^3] \leq |x^*-\mu| \mathbb E[|X_1-\mu|^2] = |x^*-\mu| \sigma^2, \\
    \sigma^2 &= \mathbb E[|X_1-\mu|^2] \geq p|x^*-\mu|^2,
  \end{align}
  hence
  \begin{equation}
    \frac{\rho}{\sigma^3} \leq \frac{|x^*-\mu| \sigma^2}{\sigma^3} = \frac{|x^*-\mu|}{\sigma} \leq \frac{1}{\sqrt{p}}.
  \end{equation}
\end{IEEEproof}

\subsection{Regarding $I^*$ and the relation between the bounds}

\begin{lemma}
  \label{lem:ipn}
  With $P^n_{UV}$ defined as in \Cref{thm:achievability}, $I(P^n_{UV}) = I^*(\delta_n) + o(\delta_n)$.
\end{lemma}

\begin{IEEEproof}[Proof of \Cref{lem:ipn}]
We only have to show that $I(P^n_{UV}) \leq I^*(\delta_n) + o(\delta_n)$. By convexity of the map $Q_{V|U} \mapsto I(P_UQ_{V|U})$, and by definition of $I^*$ and $P^n_{UV}$,
\begin{align}
	I(P^n_{UV}) 
	&\leq (1-\eta_n) I(Q^*_{UV}(\delta_n)) + \eta_n I(P_{UV}) \\
	&= (1-\eta_n) I^*(\delta_n) + \eta_n I^*(0).\end{align}
The function $I^*$ has an inherent structure: it is convex, nonincreasing, continuous and right-differentiable at $0$---this is the subject of \Cref{lem:istarprop}. This implies in particular that
\begin{align}
	I(P^n_{UV}) 
	&\leq (1-\eta_n) (I^*(0) + \partial_+ I^*(0) \delta_n + o(\delta_n)) + \eta_n I^*(0) \\
	&= I^*(0) + (1-\eta_n) \partial_+ I^*(0) \delta_n + o(\delta_n)\\
	&= I^*(0) + \partial_+ I^*(0) \delta_n + o(\delta_n)\\
	&= I^*(\delta_n) + o(\delta_n).
\end{align}
\end{IEEEproof}

\begin{lemma}
\label{lem:istarprop}
The function $I^* \colon \mathbb R_+ \to \mathbb R_+$ is convex, nonincreasing, continuous and (right-)differentiable at $0$.
\end{lemma}

\begin{IEEEproof}
  $I^*$ is convex, merely by convexity of the objective function and the affine dependence of the constraints in $\delta$. Its monotonicity follows from that of the constraint set. 
	
  Since the objective $I(Q_{UV})$ is convex and locally bounded in $Q_{UV}$ near $P_{UV}$ (with marginal $Q_U=P_U$), it is locally Lipschitz continuous, there exists $K>0$ such that 
  \begin{align}
    &Q_{UV} \in \mathcal N_\delta(P) \text{ and } Q_U=P_U \nonumber \\
    &\implies |I(Q_{UV}) - I(P_{UV})| \leq K \norm{Q_{UV}-P_{UV}}_\infty.
  \end{align}
  Hence $|I^*(\delta)-I^*(0)|\leq K\delta$, proving continuity at $0$. Regarding the right-differentiability, the map 
	\begin{equation}
		\delta> 0 \mapsto \frac{I^*(\delta)-I^*(0)}{\delta}
	\end{equation}
	is nondecreasing by convexity and lower-bounded by $-K$, hence admits a limit, i.e., $I^*$ is right-differentiable at $0$.

\end{IEEEproof}

\subsection{Analysis of the KKT system}

\begin{IEEEproof}[Proof of \Cref{lem:vnprop}]
  The KKT conditions can be rewritten as follows: a feasible point $Q_{UV} \in \mathbb R^{\mathcal U\times\mathcal V}$ (i.e., such that $Q_U = P_U$ and $\norm{Q_{UV}-P_{UV}}_\infty\leq \delta$) is optimal if and only if there exist Lagrange multipliers $\lambda_u$ for the source constraints such that for all $(u,v) \in \mathcal U\times\mathcal V$,\begin{equation}
    g_{uv}(Q_{UV}) \!\triangleq\! \log \frac{Q(u,v)}{P(u)Q(v)} 
    \!\begin{cases}
    \geq \lambda_u &\text{if } Q(u,v) = P(u,v)-\delta,\\
    \leq \lambda_u &\text{if } Q(u,v) = P(u,v)+\delta,\\
    = \lambda_u &\text{otherwise.}
  \end{cases}
  \end{equation}
  This is because when $\lambda,\alpha,\beta$ are KKT multipliers, $\alpha_{uv} = 0$ if $Q(u,v) > P(u,v)-\delta$ and $\beta_{uv} = 0$ if $Q(u,v) < P(u,v)+\delta$.

  For all $\delta>0$ small enough, for all $Q_{UV}$ feasible, for all $u\in\mathcal U$, the values $(g_{uv}(Q_{UV}))_{v\in\mathcal V}$ are all distinct and ordered in the same way as $P(u|v)$ thanks to \Cref{ass:generic}. Fix an optimal solution $Q_{UV}$ and call $\mathcal V_u^+$ the set of $v$ such that $Q(u,v) = P(u,v)+\delta$, and $\mathcal V_u^-$ the set of $v$ such that $Q(u,v) = P(u,v)-\delta$. Call $\mathcal V_u^=$ the remainder. By the KKT condition above, 
  \begin{equation}
    \min_{v\in\mathcal V^-_u} ~g_{uv}(Q_{UV}) \geq \lambda_u \geq \max_{v\in\mathcal V^+_u} ~g_{uv}(Q_{UV}).
  \end{equation}
  Moreover, for all $v \in \mathcal V_u^=$,
  \begin{equation}
    \lambda_u = g_{uv}(Q_{UV}).
  \end{equation}
  In particular, either $\mathcal V_u^=$ is empty or has exactly one element. Since $Q(u) = P(u)$, the sum of the deviations from $P(u,v)$ for $v$ in $\mathcal V_u^+$ and $\mathcal V_u^-$ must cancel out in either case, i.e.,
  \begin{equation}
    |\mathcal V_u^+| = |\mathcal V_u^-|.
  \end{equation}
  This analysis determines precisely $\mathcal V_u^+,\mathcal V_u^-$: they are the same for all optimal solutions $Q_{UV}$, i.e., $\mathcal V^+_u$ contains the first half of the $v\in\mathcal V$ ordered by increasing values of $P(u|v)$, $\mathcal V^-_u$ contains the second half, and if $|\mathcal V|$ is odd, neither contain the middle $v$. This in turn determines the values $Q(u,v)$ for all $Q_{UV}$ optimal solution, hence uniqueness. Note that $Q^*_{UV}(\delta)$ is affine in $\delta$. Finally, let $v^+_u$ be the largest element of $\mathcal V_u^+$ and $v^-_u$ the smallest element of $\mathcal V_u^-$ when $\mathcal V$ has even cardinal, and let $v^+_u=v^-_u$ be the middle element when $\mathcal V$ has odd cardinal. The KKT conditions impose exactly that
  \begin{equation}
    g_{uv^+_u}(Q^*_{UV}(\delta)) \geq \lambda_u \geq g_{uv^-_u}(Q^*_{UV}(\delta)).
  \end{equation}
  The continuity of $Q^*_{UV}(\delta)$ in $\delta$ then implies the continuity of the bounds on $\lambda_u$, and of 
  \begin{equation}
    V^*(\delta) = \max_{\sigma \in \{-,+\}^\mathcal U} \mathsf{Var}\!\left[\left(g_{uv_u^{\sigma(u)}}(Q^*_{UV}(\delta))\right)_{u\in\mathcal U}\right].
  \end{equation}

  \end{IEEEproof}

  \fi

\end{document}